\documentclass[sigconf,nonacm]{acmart}

\usepackage{xspace}
\usepackage[ruled,vlined,linesnumbered]{algorithm2e}
\SetAlFnt{\small}
\SetAlCapFnt{\small}

\newcommand{\sys}{Sieve\xspace}
\newcommand{\union}{\textsf{union}\xspace}
\newcommand{\extent}{\textsf{extent}\xspace}
\newcommand{\topk}{top-$k$\xspace}
\newcommand{\nope}{NoPE\xspace}
\newcommand{\rope}{RoPE\xspace}

\definecolor{algConv}{HTML}{C8822D}
\definecolor{algConvBg}{HTML}{FCF1E2}
\definecolor{algAttn}{HTML}{4A6FA5}
\definecolor{algAttnBg}{HTML}{EDF2F9}
\definecolor{algWaitBg}{HTML}{F7EDEC}
\newcommand{\algrole}[3]{{\setlength{\fboxsep}{1.2pt}\colorbox{#1}{\textbf{\textcolor{#2}{#3}}}}}
\newcommand{\algwait}[1]{{\setlength{\fboxsep}{1.2pt}\colorbox{algWaitBg}{$#1$}}}
\newcommand{\figtwo}[1]{\includegraphics[width=\textwidth]{figs/#1_2col.pdf}}
\newcommand{\figone}[1]{\includegraphics[width=\columnwidth]{figs/#1_1col.pdf}}

\begin{document}
\raggedbottom

\title{\sys: Adaptive Late Materialization of FP8 KV for Sparse-Attention Prefill}

\author{\normalsize Siran Liu,\hspace{.3em} Changxu Shao,\hspace{.3em} Jie Hu,\hspace{.3em} Qian Cheng,\hspace{.3em} Guancheng Du,\hspace{.3em} Weikang Wu,
  Donghua Jiang,\hspace{.3em} Theo Tang,\hspace{.3em} Haimeng Ren,\hspace{.3em} Zhonghan Lin,\hspace{.3em} Chuwen Zhang,\hspace{.3em} Runzhi Fan,\hspace{.3em} Shengying Wei,
  Haipeng Ming,\hspace{.3em} Yang Xue,\hspace{.3em} Wei Liu$^{*}$,\hspace{.3em} Kai Liu,\hspace{.3em} Jianchen Zhu\\[2pt]
  \normalsize Tencent Inc., China\\[-4pt]
  \normalsize sethranliu@tencent.com, reedlauliu@tencent.com}
\renewcommand{\shortauthors}{Liu et al.}

\begin{abstract}
In agentic LLM serving, most prefills append new tokens to a long, mostly cached context.
Sparse attention bounds the work per query, and an FP8 KV cache holds nearly twice as many tokens as a BF16 cache.
To preserve model accuracy, the attention still computes in BF16, so every entry it reads must first be converted.
Serving systems convert either the whole context before the attention, which suits fresh prefills, or each selected entry once per query, which suits decode.
Appends fit neither: on each GPU, an append of up to 2K tokens reads only 5--31\% of a 64K--208K-token context, and each entry it reads is selected by about 11 of its queries.
They call for late materialization, as in column stores: converting only the entries that a request reads, each once, after the indexer has chosen them.
Late materialization pays off only when it is chosen per request and hidden under the attention.
We present \sys, a sparse attention operator that reads an FP8 KV cache, computes in BF16, and chooses per request, on the GPU, whether to convert the union of the selections or the whole context.
\sys hides the conversion in a dedicated warp group of a persistent attention kernel, converts into a buffer of fixed size, and computes its results with any number of its blocks resident.
Its output is bitwise identical to whole-context conversion.
On the prefill steps of an agentic trace replayed on datacenter GPUs, \sys is $1.43\times$ faster than whole-context conversion followed by FlashMLA on the 56\% of steps that contain only appends, and $1.32\times$ faster on average.
\end{abstract}

\maketitle

\renewcommand{\thefootnote}{}\footnotetext{*\,Corresponding author.}\renewcommand{\thefootnote}{\arabic{footnote}}

\section{Introduction}

\begin{figure}[t]
  \centering
  \figone{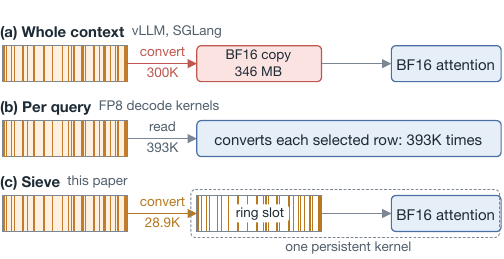}
  \caption{\sys converts only the entries that an append reads, each once, inside the attention kernel. On an append with 192 queries on one GPU and a 300K-token context, whole-context conversion converts all 300K entries, per-query conversion 393K across its queries, and \sys only the 28.9K-entry union, once.}
  \label{fig:approaches}
\end{figure}

Agentic workloads have made long, mostly cached prompts the common case of LLM prefill.
A coding or tool-using agent resends its growing session with every turn, and since prefix caching keeps the KV of earlier turns, prefill computes only the newest tokens, which attend to the cached context.
In a trace of agentic traffic, prompts average about 100K tokens, and most of their tokens are already cached (\S\ref{sec:mot-workload}).
Sparse attention and FP8 KV caches make such prompts affordable.
DeepSeek Sparse Attention (DSA)~\cite{dsv32}, for example, lets every query attend to only $k = 2048$ entries chosen by a lightweight indexer, which keeps the work per query fixed as the context grows.
An FP8 KV cache holds nearly twice as many tokens as a BF16 cache in the same memory, so more and longer sessions stay resident.

Storing KV in FP8, however, does not mean computing in FP8.
To preserve model accuracy, production systems still compute the attention in BF16~\cite{flashinfer,qserve,marlin}.
This split comes at a cost: every entry that the attention reads must first be converted to BF16, and which entries it reads is known only once the indexer has run.
The question is not whether to convert, but where and how often.

Serving systems answer this question with one of two extremes.
Decode kernels use \emph{per-query conversion}: each query converts the entries it selects inside the kernel~\cite{flashmla-fp8}, which suits decode, where a query reads only $k$ entries of its context.
Prefill paths use \emph{whole-context conversion}: they convert each request's whole context before the attention~\cite{vllm-flashmla}, because the queries of a fresh prefill read every entry, each many times.

Agentic \emph{appends}, which add a few hundred to a few thousand tokens to a much longer context, fall between these extremes.
Their queries read a small, overlapping, and scattered part of that context.
On each GPU (\S\ref{sec:bg-dsa}), we find that appends of up to 2K tokens to contexts of 64K--208K tokens read only 5--31\% of their context, and that each entry they read is selected by about 11 queries (\S\ref{sec:mot-overlap}).
Whole-context conversion therefore converts 3--20$\times$ as many entries as needed, and this conversion takes about half of the attention call (\S\ref{sec:mot-cost}).
Per-query conversion converts only what is read, but converts each entry again for every query that selects it (Figure~\ref{fig:approaches}).

What appends call for is \emph{late materialization}: converting only the entries that a request reads---the \emph{union} of its queries' selections---each once, after the indexer has chosen them.
Column stores follow the same strategy when they build only the tuples that pass a filter~\cite{abadi-materialization}; here the indexer is the filter and the attention is the consumer.
Late materialization pays off only when it is chosen per request and hidden under the attention.
Choosing per request matters because most prefill steps mix fresh prefills, which read their whole context, with appends, which read little of it.
Hiding matters because a separate pass that converts the union before the attention adds its full time to the call.
Doing both inside one attention operator raises three challenges.
\begin{itemize}
\item \textbf{C1: choosing cheaply on the GPU.} Which conversion is cheaper for a request depends on how much of the context its queries select, which only the indexer's output reveals. The operator must therefore choose on the GPU, for each request, without first paying for the exact union.
\item \textbf{C2: fitting the converter.} The BF16 attention kernel already occupies most of the registers and on-chip memory of each SM, so the converter must work with what is left. Its output must also fit into a buffer of fixed size, even when a batch has more requests than the buffer can hold at once.
\item \textbf{C3: waiting across blocks.} Hiding the conversion makes the attention in one block wait for entries that converters in other blocks produce. The GPU does not guarantee that all blocks of a kernel run at the same time, so a block can wait forever for a producer that never gets an SM.
\end{itemize}

We present \sys, a sparse attention operator for prefill that reads an FP8 KV cache and computes in BF16.
Like a sieve, it converts only the entries that pass the indexer, each at most once, and only for requests where this is cheaper than converting the whole context.
For C1, an \emph{adaptive conversion policy} works at two levels (\S\ref{sec:policy}): the host sends batches that would gain little straight to whole-context conversion, and the GPU decides for each remaining request whether to convert its union or its whole context, using simple rules and a cheap estimate of the union's size.
To hide the conversion, \sys extends our persistent BF16 attention kernel, which claims queries dynamically (\S\ref{sec:kernel-base}).
For C2, a \emph{converter warp group} runs beside its attention warp groups, converts entries in registers without shared memory, and writes them into a ring of fixed total size that requests reuse (\S\ref{sec:kernel-roles}, \S\ref{sec:kernel-ring}).
For C3, \emph{ordered claiming} hands out conversion chunks and queries from global counters in dependency order, so that conversion and attention complete for any number of resident blocks (\S\ref{sec:kernel-sync}).
Because \sys changes neither the conversion arithmetic nor the attention arithmetic, its output is bitwise identical to whole-context conversion followed by the same kernel.

Our contributions are as follows:
\begin{itemize}
\item We show that in agentic prefill, appends read a small, overlapping, and scattered part of a long context, so that both existing conversion strategies do several times the necessary work (\S\ref{sec:motivation}).
\item We design \sys, which applies late materialization per request on the GPU: an adaptive policy chooses between converting the union and the whole context, and a fused kernel hides the conversion inside our persistent BF16 attention kernel, within a buffer of fixed size and under partial residency (\S\ref{sec:policy}, \S\ref{sec:kernel}).
\item We implement \sys in vLLM and evaluate it on an agentic trace replayed on datacenter GPUs: it is $1.43\times$ faster than whole-context conversion followed by FlashMLA on the 56\% of prefill steps that contain only appends, and $1.32\times$ faster on average (\S\ref{sec:impl}, \S\ref{sec:eval}).
\end{itemize}

\section{Background}

\subsection{Serving Sparse Attention}
\label{sec:bg-dsa}

DeepSeek Sparse Attention (DSA)~\cite{dsv32} attaches a lightweight indexer to every attention layer.
For each query token, the indexer scores all preceding tokens and keeps the $k = 2048$ highest; the attention then reads only those $k$ entries.
DSA uses multi-head latent attention (MLA)~\cite{dsv2} in its multi-query form, in which all query heads share one key-value (KV) entry per token.
The entry is a 576-dimensional latent vector: 512 dimensions without positional encoding (NoPE) followed by 64 dimensions with rotary positional encoding (RoPE).
The whole vector serves as the key, and its first 512 dimensions as the value.

Serving systems keep each request's KV in a paged cache~\cite{vllm}: entries live in pages of 64 or 128 tokens (the block size), and a block table maps the request's context positions to pages.
To keep long sessions resident, the cache stores entries in FP8.
The standard layout~\cite{flashmla-fp8,vllm-flashmla} quantizes the \nope part to FP8 E4M3 with one FP32 scale per 128 values and keeps \rope in BF16.
An entry then takes 656 bytes instead of the 1152 bytes of a BF16 entry, and the cache holds $1.76\times$ as many tokens in the same memory.
\emph{Converting} an entry multiplies each E4M3 value by its scale and rounds the product to BF16; the \rope part is already BF16.
Lower-precision caches, such as 4-bit and 2-bit KV~\cite{qserve,kivi}, follow the same split of storage and compute precision, and each of their conversions costs more per byte stored.

Long prompts are commonly prefilled with context parallelism (CP)~\cite{metacp}, which splits a request's new tokens among the $P$ GPUs of a node; every GPU holds the KV of the whole context.
The new tokens are split into $2P$ slices, and each GPU processes one slice from each end of the sequence, which balances the causal work; we call these two slices the request's \emph{CP segments} on that GPU.

\paragraph{Notation.}
We describe execution on one GPU of the CP group, with $P = 8$.
A request has $L$ cached tokens and $q$ new tokens, and we write its shape as $q$@$L$.
On the GPU, its two CP segments hold $n \approx q/P$ queries.
The request's \emph{extent} is the range of positions $[0, \bar L)$ that its queries on the GPU can attend to; whole-context conversion converts all of it, and $\bar L$ is close to $L$ when $q \ll L$.
The request's \emph{union} $U \subseteq [0, \bar L)$ is the set of positions that at least one of its $n$ queries selects, and its \emph{coverage} is $\rho = |U|/\bar L$.
The \topk indices of the $n$ queries fill $nk$ index slots, and $|U| \le nk$.

\subsection{GPU Execution Model}

High-performance attention kernels are \emph{warp-specialized}~\cite{fa3}: each warp group of a thread block (four warps, 128 threads) takes one role, such as issuing memory copies or computing the attention over the data another group has fetched.
Registers can be redistributed among these roles at run time, and the warp groups pass data to one another through shared memory, guarded by barriers.
Bulk copies between global and shared memory are issued asynchronously to a copy engine.
Because that engine and the tensor cores reach memory through an asynchronous proxy, data written by ordinary stores becomes visible to them only after a proxy fence.

\emph{Persistent} kernels launch about one block per streaming multiprocessor (SM), and each block loops over work items; this amortizes per-block setup and, when blocks claim items dynamically, balances load~\cite{pod,mpk}.
Blocks on different SMs coordinate through global memory, with atomic operations and fences that carry release and acquire semantics, and a block may wait for a value that another block writes.
However, the GPU does not guarantee that the blocks of a kernel are \emph{co-resident}, i.e., run at the same time~\cite{cuda-coop}.
Serving systems routinely leave part of the GPU to other kernels: collective communication runs as kernels, and libraries such as DeepEP~\cite{deepep} reserve a configurable number of SMs for it.
Programmatic dependent launch~\cite{cuda-pdl} also lets a kernel start while its predecessor still holds SMs.
Some blocks of a kernel then start only after others finish, and a block that waits for a value from a block that has not started can wait forever~\cite{cusync}.
Cooperative launch guarantees co-residency, but only for a kernel that holds all the SMs it needs; such a kernel cannot leave SMs to concurrent kernels.
\sys must instead make progress under \emph{partial residency}, with only some of its blocks resident (C3).

Our BF16 attention kernel runs one block per SM and already uses most of the SM's on-chip memory and registers (\S\ref{sec:kernel-roles}).
This leaves little room for the conversion (C2).

\section{Motivation}
\label{sec:motivation}

\subsection{Agentic Prefill}
\label{sec:mot-workload}

\begin{figure*}[t]
  \centering
  \figtwo{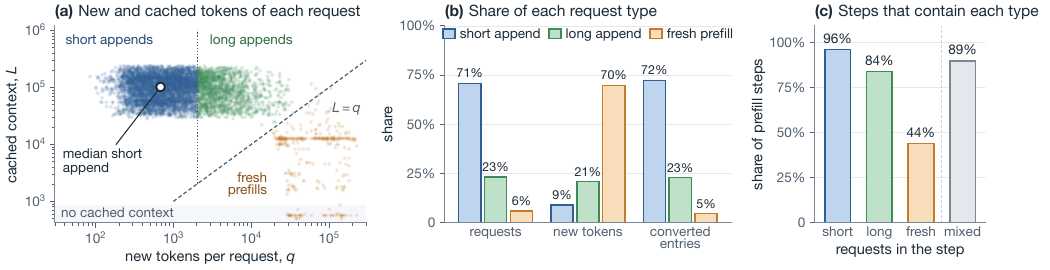}
  \caption{Agentic prefill traffic is dominated by appends. (a) New and cached tokens of each request of an agentic trace. (b) Each type's share of the requests, of the new tokens, and of the entries that whole-context conversion converts. (c) Share of prefill steps that contain each type; mixed steps contain two or three types.}
  \label{fig:workload}
\end{figure*}

Agentic workloads are multi-turn, with long contexts and short appends~\cite{dualpath}.
We study a trace of agentic traffic served by Hy4, a model with DSA, which we replay on one prefill node.
Its prompts average about 100K tokens, and most of their tokens are already cached from earlier turns of the same session.
We classify requests by their number of new tokens $q$ and cached tokens $L$:
\begin{itemize}
\item \emph{Short append} ($L \ge q$, $q \le$ 2K): typically a tool result or a follow-up turn of an agent session;
\item \emph{Long append} ($L \ge q$, $q >$ 2K): typically an appended document or a larger follow-up;
\item \emph{Fresh prefill} ($L < q$): typically the first turn of a session, often behind a cached system prompt.
\end{itemize}
Appends dominate the trace (Figure~\ref{fig:workload}): they are 94\% of the requests and, under whole-context conversion, 95\% of the converted entries.
Short appends alone are about 70\% of the requests and typically add a few hundred tokens to a context of about 100K.
Fresh prefills are only 6\% of the requests but carry 70\% of the new tokens, and so most of the attention work.
Because each prefill step batches several requests, 89\% of the steps mix two or three request types.

\subsection{What Appends Read}
\label{sec:mot-overlap}

\begin{figure*}[t]
  \centering
  \figtwo{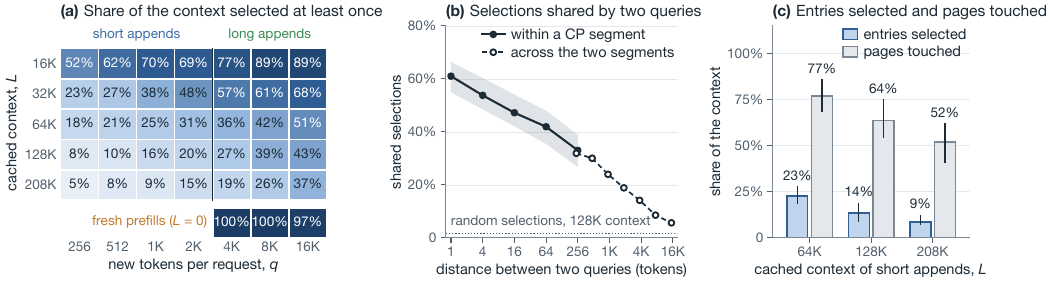}
  \caption{The queries of an append read a small, overlapping, and scattered part of its context. (a) Coverage $\rho$: the share of its extent that a request reads; whole-context conversion converts all of it. (b) Share of selections that two queries of an append have in common, against the distance between them. (c) Coverage of short appends and the share of 64-token pages that their selections touch, as medians with interquartile ranges.}
  \label{fig:overlap}
\end{figure*}

We capture the model's \topk selections for requests built from sessions of the trace, at controlled $q$ and $L$, and compute each request's union on one GPU (Figure~\ref{fig:overlap}).

\paragraph{Small.}
Fresh prefills read nearly all of their context (Figure~\ref{fig:overlap}a), the case that whole-context conversion was designed for.
In contrast, appends of up to 2K tokens to contexts of 64K--208K tokens read only 5--31\% of their context, so whole-context conversion converts 3--20$\times$ as many entries as they read.
Coverage grows with $q$ and shrinks with $L$.

\paragraph{Overlapping.}
Nearby queries select largely the same entries (Figure~\ref{fig:overlap}b), because they attend to the same parts of the context: the start of the session, recent turns, and spans that many queries return to.
Two adjacent queries of an append share 61\% of their selections, against 1.6\% for two random sets of the same size, and queries 2K tokens apart still share 19\%.
Because of this overlap, each entry that a short append reads is selected by about 11 of its queries, and per-query conversion converts it once for each of them.
The overlap decays with distance in the same way across the two CP segments of a request as within one segment, so planning the two segments as one request converts a third fewer entries.

\paragraph{Scattered.}
The entries that an append reads are spread across the context (Figure~\ref{fig:overlap}c).
For appends of up to 2K tokens, they touch 52--77\% of the 64-token pages.
Converting only the touched pages would still convert 3--6$\times$ as many entries as are read.

The overlap between queries is the regularity that \sys exploits. It makes converting each request's union far cheaper than converting per query, and it also lets \sys plan the two CP segments of a request together, order the conversion by first use, and estimate the union from a few sampled queries.

\subsection{Why Simple Fixes Fall Short}
\label{sec:mot-cost}

Converting entries that no query reads is expensive.
With whole-context conversion followed by our BF16 kernel, the conversion takes about half of the call time on steps that contain only short appends, and about two thirds of the call for a batch of 512-token appends to 128K-token contexts.

Simple alternatives each fix one case at the expense of another.
Converting only the union in a separate pass before the attention~\cite{sglang-36446} saves conversion on appends, but the pass runs before the attention rather than under it: it slows the fresh prefills that carry most of the attention work, and over the trace it is slower than converting every entry.
Choosing per batch between whole-context and per-query conversion, as SGLang's \texttt{flashmla\_\allowbreak{}auto} backend does~\cite{sglang-dsa}, cannot serve both kinds of requests when they share a step, as 89\% of steps do.
Converting only the touched pages saves little, because the selections touch most pages, and computing the attention in FP8~\cite{sglang-q8kv8} avoids the conversion but changes the model's numerics.

These failures point to what a design must do.
It must convert the union for appends but keep whole-context conversion for fresh prefills, and decide this request by request, since most steps contain both.
It must make the decision on the GPU, where the selections appear only once the indexer has run.
And it must run the conversion under the attention rather than before it, so that fresh prefills, which carry most of the attention work, do not slow down.
Meeting these requirements inside one attention kernel raises the three challenges outlined in the introduction.

\section{\sys Overview}

\begin{figure*}[t]
  \centering
  \figtwo{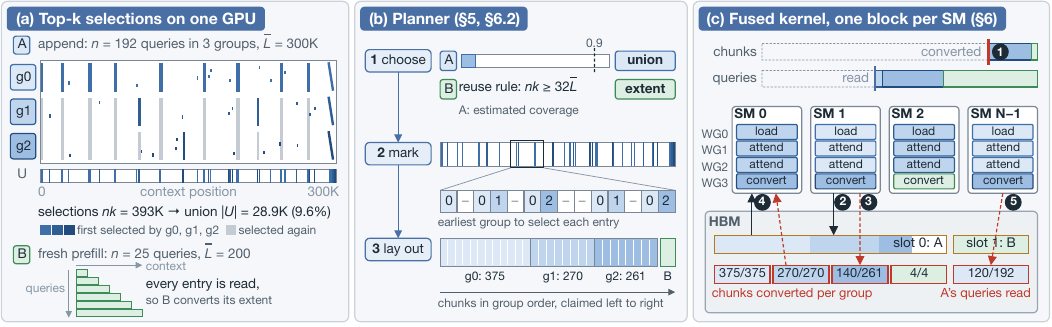}
  \caption{\sys on two example requests: an append A and a fresh prefill B. (c) On every SM, converters \textcircled{\scriptsize 1} claim chunks in order, \textcircled{\scriptsize 2} convert them into the request's ring slot, and \textcircled{\scriptsize 3} count converted chunks per group; a query of group $g$ \textcircled{\scriptsize 4} starts once groups 0 through $g$ are complete and gathers its entries from the ring; after its last $QK^\top$ it \textcircled{\scriptsize 5} adds itself to the slot's readers, which a later request mapped to the same slot waits for.}
  \label{fig:overview}
\end{figure*}

\sys is a single attention operator that replaces both the whole-context conversion pass and the BF16 sparse attention kernel of a DSA prefill layer.
Figure~\ref{fig:overview} follows two requests through it.

\paragraph{Interface.}
\sys takes the BF16 queries of a batch, the paged FP8 KV cache with each request's block table, and the \topk indices of every query, given as positions in the request's context.
It returns the BF16 attention output of every query.
The caller provides a workspace with two parts: a ring of slots that hold converted BF16 \nope vectors, and a small control area for planning results and synchronization counters.
\sys leaves the control area zeroed at the end of every call, so consecutive calls on a stream reuse it without a separate clearing kernel.

\paragraph{Planning and execution.}
Before each call, the host checks, from request lengths it already knows, whether the batch would gain from converting less; if not, it routes the batch to whole-context conversion followed by the same BF16 kernel.
Otherwise, the call runs in two stages on the GPU.
The \emph{planner} (\S\ref{sec:policy}, \S\ref{sec:kernel-convert}) chooses for each request between \union mode, which converts only the union of its selections, and \extent mode, which converts its whole extent.
It then splits the conversion into \emph{chunks} and lays them out in the order in which the request's \emph{query groups}, runs of consecutive queries, first need them.
The \emph{fused kernel} (\S\ref{sec:kernel}) is a persistent kernel in which every block runs a converter warp group alongside the warp groups of our BF16 attention kernel.
The converters claim chunks and write the converted \nope vectors into the ring.
The attention warps claim queries, wait until the chunks of their group are converted, read \nope from the ring, and read \rope directly from the cache.
A ring slot is reused by a later request only after every query of the earlier request has read it.

\paragraph{Guarantees.}
\emph{Bitwise-identical output:} the converters compute every BF16 value as whole-context conversion does, and the attention warp groups run the arithmetic of the BF16 kernel unchanged.
\emph{Graph capture:} each layer's call can be captured in a CUDA graph, because the planner and the fused kernel use fixed grids and a workspace at fixed addresses, and keep all of their decisions on the GPU.
\emph{Bounded buffer:} the ring has a fixed size, independent of the number of requests in a batch and of their total context.
\emph{Partial residency:} conversion and attention complete for any number of resident blocks, so the caller may leave SMs to communication and other concurrent kernels; only the bookkeeping that prepares the next call waits for every block.

\section{Adaptive Conversion Policy}
\label{sec:policy}

\begin{figure}[t]
  \centering
  \figone{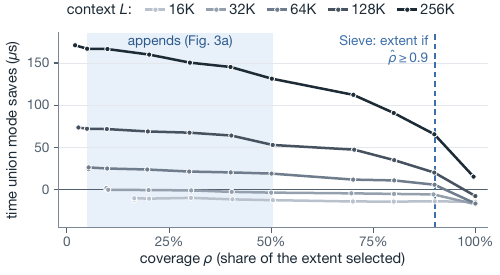}
  \caption{The faster mode depends on both coverage and context length. Time that \union mode saves over \extent mode for a single request with 8K new tokens, against its coverage, on synthetic selections. The dashed line is the threshold on the estimated coverage (\S\ref{sec:policy-rule}); shading marks the appends of Figure~\ref{fig:overlap}a with $L \ge 64$K.}
  \label{fig:policy}
\end{figure}

\sys applies late materialization per request: for each request, it converts either the union of its selections or its whole extent, and it makes this choice on the GPU, after the indexer has run and before the attention needs the entries.

\subsection{Two Conversion Paths}

\paragraph{Extent mode.}
The whole extent $[0, \bar L)$ is converted in position order.
A chunk is 32 consecutive entries within one page: the converter looks up the page in the block table once and streams the chunk's entries.
The mode needs no planning, and its accesses are contiguous, but it converts every entry whether or not it is read.

\paragraph{Union mode.}
Only the union $U$ is converted.
The planner scans the $nk$ index slots once and lists the exact union.
A chunk is 32 listed entries; the converter looks up each entry's page separately and reads entries scattered across the context.
A listed entry costs more than a streamed one, and listing the union takes work proportional to $nk$ even when the union turns out to be large.

\paragraph{Crossover.}
Which mode is cheaper depends on the coverage $\rho$.
Because the attention warps hide part of either conversion inside the fused kernel, we locate the crossover by measuring both modes on the same requests (Figure~\ref{fig:policy}).
On short contexts, \extent mode is faster or the two modes differ little.
On longer contexts, the crossover moves toward higher coverage, for two reasons.
First, at a fixed coverage, the entries that \union mode saves grow with $\bar L$, whereas its planning cost depends only on $nk$.
Second, converting entries that no query reads takes SM time away from the attention warps that share the SM.

\paragraph{Planning unit.}
On each GPU, a request has two CP segments that read the same context.
\sys plans them as one request, concatenating their queries and selections, so that an entry that both segments select is converted only once.

\subsection{Choosing the Path}
\label{sec:policy-rule}

\sys chooses the path at two levels, and each level uses only the information it already has.
The host knows the lengths of a batch's requests before the call; the GPU knows their selections only after the indexer runs.

\paragraph{Batch dispatch.}
\label{sec:policy-dispatch}
Some batches would gain too little to justify the planner and the cross-SM synchronization: batches of fresh prefills, and batches whose requests have little context in total.
The host routes such a batch to whole-context conversion followed by the same BF16 kernel when $\kappa \le \kappa_0 + \alpha N$.
Here $\kappa = \sum_b \bar L_b$ is the number of positions that whole-context conversion would convert on this GPU, and $N = \sum_b n_b$ is the number of queries.
We set $\kappa_0 = 250$K positions and $\alpha = 20$ positions per query (\S\ref{sec:eval-overhead}).
Both paths compute bitwise-identical outputs.

\paragraph{Per-request rules.}
On the fused path, the first planner kernel chooses the mode of every request on the GPU, after the indexer runs and before any conversion starts, by three rules in order:
\begin{enumerate}
\item \textbf{Capacity.} If $nk < \bar L$, \sys chooses \union mode: since $|U| \le nk < \bar L$, it converts fewer entries than \extent mode. This rule needs no estimate and takes the shortest appends to the longest contexts, such as 320 new tokens to a 142K-token context.
\item \textbf{Reuse.} If $nk \ge 32\,\bar L$, \sys chooses \extent mode: with at least 32 index slots per position, the union covers nearly the whole extent. This rule takes every fresh prefill, and the appends that are long relative to their context.
\item \textbf{Estimate.} Otherwise, \sys estimates the coverage and chooses \extent mode if the estimate $\hat\rho$ is at least 0.9 (Figure~\ref{fig:policy}), and \union mode otherwise.
\end{enumerate}
A single threshold suffices although the crossover moves with $L$, because few requests lie near any crossover: on long contexts the coverage of appends lies well below it, and on short contexts the extent is small enough that converting all of it costs no more than converting the union (Figure~\ref{fig:policy}).

\paragraph{Union estimate.}
The estimate rule needs the size of the union before the union is computed, that is, the number of distinct positions among the $nk$ selections of a request.
\sys samples four queries, evenly spaced over the request so that both CP segments are represented.
Four warps of the planner block each hash the selections of one sampled query into a $2^{18}$-bit bitmap in shared memory, and linear counting~\cite{linearcounting} estimates the number $u_4$ of distinct positions in the sample.
Because the queries overlap, the union grows sublinearly with their number, and \sys extrapolates the sample to all $n$ queries with an exponent $\beta$ (\S\ref{sec:eval-overhead}):
\begin{equation}
\hat\rho = \min\!\big(1,\; u_4 \cdot (n/4)^{\beta} / \bar L\big), \qquad \beta = 0.35.
\end{equation}
The estimate only selects the mode; a request in \union mode still converts its exact union.

\section{The Fused Kernel}
\label{sec:kernel}

\begin{figure*}[t]
  \centering
  \figtwo{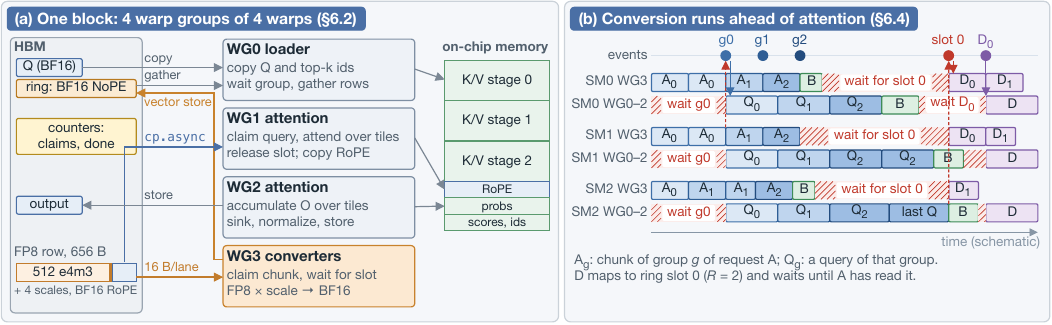}
  \caption{Converters fit beside the BF16 attention pipeline in one block and run ahead of it. (a) One block: each HBM object sits in the row of the warp group that uses it; on-chip memory is partitioned as in the BF16 kernel. (b) Schematic timeline on three SMs: converters run ahead in query-group order, and the attention of a group starts at the event that completes it.}
  \label{fig:kernel}
\end{figure*}

The fused kernel extends our persistent BF16 attention kernel (\S\ref{sec:kernel-base}) with a converter warp group that writes into a bounded ring (\S\ref{sec:kernel-roles}, \S\ref{sec:kernel-ring}), and it coordinates the two through ordered claiming (\S\ref{sec:kernel-sync}).

\subsection{A Persistent BF16 Kernel}
\label{sec:kernel-base}

Our BF16 sparse MLA prefill kernel follows the warp-specialized design of FlashMLA's sparse prefill kernel~\cite{flashmla}.
A loader warp group fetches the selected key-value rows with asynchronous copies, and two more compute the attention over them (Figure~\ref{fig:kernel}a).

The kernel launches one block per SM, and one warp of each block claims queries from a global counter, keeping a few claimed queries queued.
The next query is loaded into a key-value stage as soon as the current query frees it, so the pipeline never drains between queries.
Draining would be expensive at this size: a query attends to only $k$ entries, and setting up a block for it initializes barriers and loads the query.
Within a query, the kernel prefetches the indices and \rope rows of upcoming tiles, and the two warps that split a tile's scores agree with a single barrier on whether to rescale the output.
The same dynamic claiming lets the fused kernel run under partial residency (\S\ref{sec:kernel-sync}).

\subsection{The Converter Warp Group}
\label{sec:kernel-roles}
\label{sec:kernel-convert}

The fused kernel adds a fourth warp group (WG3), the converters, to each block, which grows to 512 threads.
The converters read FP8 rows into registers, convert them, and write BF16 rows directly to the ring in global memory, without touching the on-chip memory that the attention roles already fill.
Registers are redistributed among the four roles, most to the attention groups and fewest to the loader, and together they claim nine tenths of the SM's register file.

The loader could convert the rows of each tile it loads, but it would then convert an entry once for every query that selects it, which is exactly the repeated work that late materialization removes.
Instead, we give the conversion its own warp group, which converts per request rather than per query.

\begin{algorithm}[t]
\caption{Conversion and attention inside one block.}
\label{alg:kernel}
\DontPrintSemicolon
\SetAlgoNoLine
\SetAlgoNoEnd
\SetArgSty{textup}
\SetKwComment{tcp}{\textcolor{gray}{$\triangleright$\ }}{}
\SetCommentSty{algcomment}
\SetKwInput{KwShared}{Shared}
\SetKwProg{Proc}{}{}{}
\KwShared{$\mathit{ring}[0..R)$, $\mathit{chunk\_ctr}$, $\mathit{done}[b,g]$, $\mathit{chunks}[b,g]$, $\mathit{readers}[r]$, $\mathit{thr}[b]$}
\Proc{\textup{\algrole{algConvBg}{algConv}{Converter warp}\ (WG3)}}{
  $b_{\mathrm{prev}} \gets \bot$\;
  \While{$(j \gets \mathrm{claim}(\mathit{chunk\_ctr})) < N_c$}{
    $(b, g) \gets \mathrm{owner}(j)$\;
    \If{$b \ne b_{\mathrm{prev}}$}{
      \algwait{\mathrm{wait}(\mathit{readers}[b \bmod R] \ge \mathit{thr}[b])} \tcp*{slot free}
      $b_{\mathrm{prev}} \gets b$\;
    }
    \For{$\mathit{pos} \in \mathrm{chunk}(j)$}{
      $\mathit{ring}[b \bmod R][\mathit{pos}] \gets \mathrm{bf16}(\mathit{cache}[\mathit{pos}])$\;
    }
    \algwait{\mathrm{fence}_{\mathrm{proxy}};\ \mathrm{add}_{\mathrm{rel}}(\mathit{done}[b, g], 1)} \tcp*{group progress}
  }
}
\Proc{\textup{\algrole{algAttnBg}{algAttn}{Loader}\ (WG0), query $i$ of group $g$ of request $b$}}{
  \algwait{\mathrm{wait}_{\mathrm{acq}}(\mathit{done}[b, g'] = \mathit{chunks}[b, g']\ \forall g' \le g)}\;
  \lForEach{tile $T$ of the top-$k$ of $i$}{$\mathrm{gather}(\mathit{ring}[b \bmod R][T])$}
}
\Proc{\textup{\algrole{algAttnBg}{algAttn}{Attention}\ (WG1), after the last $QK^\top$ of query $i$}}{
  \algwait{\mathrm{add}_{\mathrm{rel}}(\mathit{readers}[b \bmod R], 1)} \tcp*{slot read}
}
\end{algorithm}

\paragraph{Conversion path.}
Each converter warp runs the loop of Algorithm~\ref{alg:kernel}.
It claims the next of the call's $N_c$ chunks from a global counter and looks up the chunk's request $b$ and query group $g$.
When the request differs from the warp's previous one, the warp first waits until the request's ring slot is free (\S\ref{sec:kernel-ring}).
In \extent mode, the warp looks up the chunk's page once and converts its 32 rows in order, prefetching the next rows.
In \union mode, each lane looks up one listed entry's page, and the warp converts the entries four at a time, so that several independent row loads are in flight.
Each 1\,KiB \nope row is written with vectorized stores that bypass L1 and are marked evict-first in L2, because the row is read only once more, by the loader.
After the chunk, the warp issues a proxy fence, which makes its stores visible to the copy engine, and adds one to the group's counter $\mathit{done}[b,g]$ with release semantics.

\paragraph{Conversion order.}
Converting a request's whole union before any of its attention would serialize the two within the request.
The planner instead assigns each entry of a request in \union mode to the earliest query group that selects it and lays out the request's chunks in group order.
Group $g$ then depends only on the chunks of groups 0 through $g$: the first group starts as soon as its own entries are converted, and each later group needs only the entries that no earlier group needed.
A request in \extent mode is converted in position order and waits as a single group.
If the call begins with such a request, the marking kernel converts it into the ring slot that is free at the start, so its queries do not wait for the converters.
Because converters claim chunks in this order, they run ahead of the attention by roughly the work of the next groups.

\paragraph{Attention side.}
The loader (WG0) waits until the groups of its query are converted, computes ring addresses from the selected positions, and fetches the \nope rows asynchronously.
On the attention side, a query records that it has read its ring slot once it has finished its last $QK^\top$.
The \rope part of each selected entry is copied directly from the cache, not through the ring: \rope is already BF16, and on appends each converted entry is read by far fewer queries than on fresh prefills, so the extra write would rarely be worth it.

\subsection{A Bounded Ring}
\label{sec:kernel-ring}

The ring has $R$ slots of $S$ rows of 1\,KiB, and request $b$ uses slot $b \bmod R$.
Only the \nope part is stored, 1\,KiB per row instead of the 1152 bytes of a full BF16 row.
Within a slot, each context position has its own row, so the loader computes ring addresses directly from the \topk positions, without a translation table; rows that a request does not touch cost no bandwidth.
For each batch, the host sizes $S$ to hold the longest extent of the batch's requests on this GPU and sets $R$ to as many slots as the ring's total size, a configuration parameter, allows, up to the number of requests.

When a batch has more requests than slots, later requests reuse the slots of earlier ones.
The converters of request $b$ may write into slot $b \bmod R$ only after every query of the earlier requests mapped to that slot has finished its $QK^\top$ reads.
To enforce this, each query adds one to its slot's counter $\mathit{readers}[b \bmod R]$ after its last $QK^\top$, and the planner precomputes, for every request $b$, the number $\mathit{thr}[b]$ of earlier queries that share its slot.
With a slot per request, all thresholds are zero and no converter waits.
Slots that hold only a request's union would let the ring hold more requests, but they would put a position-to-row map on the critical path of every gather, so we index slots by position instead.

\subsection{Ordered Claiming}
\label{sec:kernel-sync}

Because conversion and attention of the same request may run on different SMs, they synchronize through counters in global memory.
A producer publishes its progress with a release-ordered atomic add; a consumer polls with relaxed loads and issues an acquire fence once the counter is high enough.
A query of group $g$ waits until the chunks of groups 0 through $g$ of its request are converted, and the converters of request $b$ wait until the readers of slot $b \bmod R$ reach $\mathit{thr}[b]$.
Neither wait names a particular block.

Under these waits, every unit of work completes for any number of resident blocks.
Ordered claiming earns this by combining the classic way to prevent deadlock, a global order on what may be waited for~\cite{havender}, with one condition specific to GPUs: no work is ever owned by a block that is not resident.
Every unit of work, including each block's first query, is claimed from a global counter, so a block that has not started owns nothing that others wait for.
Order all units so that the chunks of request $b$ come before its queries, which come before the chunks of request $b+1$.
A query of request $b$ waits only for chunks of request $b$, and a converter of request $b$ waits only for queries of earlier requests: every unit waits only for units earlier in this order.
Each kind of unit is also claimed in this order from its own counter.
Hence the earliest unfinished unit never waits.
If a resident warp holds it, that warp makes progress.
If no warp holds it, no later unit of its kind has been claimed either, and the next resident warp of that kind to look for work claims it.

Only the final cleanup needs every block: each block reports to grid-wide counters, and once all blocks have reported, each clears its share of the control area for the next call.
This step completes once the blocks that were not resident start, that is, once other kernels release their SMs.

\section{Implementation}
\label{sec:impl}

\begin{figure*}[t]
  \centering
  \figtwo{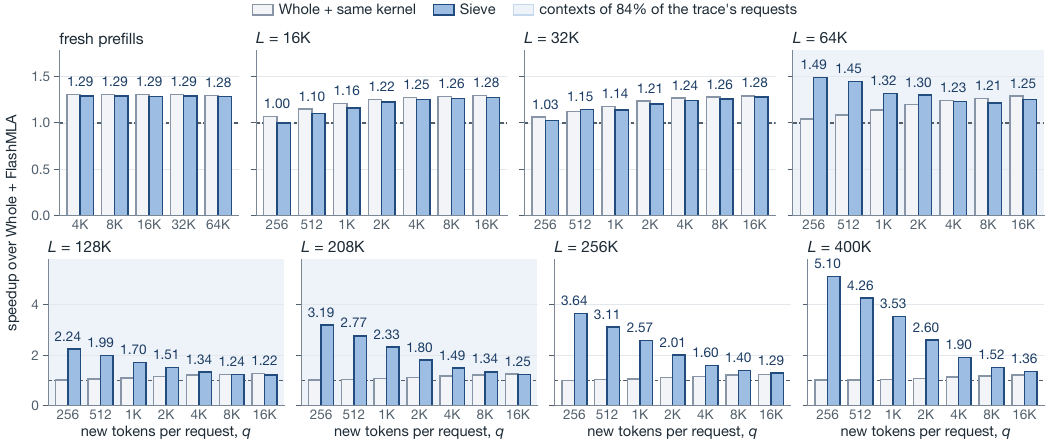}
  \caption{\sys is fastest where agentic requests lie: short appends to long contexts. Speedup over Whole + FlashMLA for batches of 8 requests of one shape $q$@$L$; the number above each pair is \sys's, and the two rows use different scales. Fresh prefills and most appends to 16K--32K-token contexts are routed to whole-context conversion with the same kernel.}
  \label{fig:coverage}
\end{figure*}

We implement the planner and the fused kernel of \sys in about 1,700 lines of CUDA C++ with CuTe.
\sys is exposed as a PyTorch operator, with a helper that sizes the workspace for a given maximum batch size, query count, and context length.
A call runs five planner kernels and the fused kernel, chained with programmatic dependent launch~\cite{cuda-pdl} so that each starts while its predecessor drains.

\paragraph{Planner.}
The first planner kernel applies the rules of \S\ref{sec:policy-rule} with one block per request and computes each request's slot threshold $\mathit{thr}[b]$.
The second, the marking kernel, scans the $nk$ index slots of a request in \union mode and records, for each position they reference, the earliest query group that selects it.
Because most entries that a group selects were also selected by an earlier group, the kernel first reads an entry's mark with a relaxed load and updates it atomically only if its own group is earlier.
The remaining three kernels count the entries of each group, compute the chunk offsets with a prefix sum, and write the entry lists together with each chunk's owner; the counting and writing kernels first aggregate within a block, which removes most global atomic updates.

\paragraph{Serving integration.}
We integrate \sys into the context-parallel prefill path of vLLM~\cite{vllm}, where, for FP8 caches, it replaces vLLM's gather-and-convert kernel and the BF16 sparse kernel.
Before each call, the backend applies batch dispatch (\S\ref{sec:policy-dispatch}).
One workspace per GPU is shared by all layers, because their calls run on one stream and each call leaves the control area zeroed.
For each batch, the backend divides the ring into slots (\S\ref{sec:kernel-ring}) and passes only the part of the control area that the batch uses, so that the clearing cost scales with the batch rather than with the workspace.
Because \sys runs under partial residency, the backend may launch fewer blocks than SMs and leave the rest to communication kernels.

\section{Evaluation}
\label{sec:eval}

\begin{figure}[t]
  \centering
  \figone{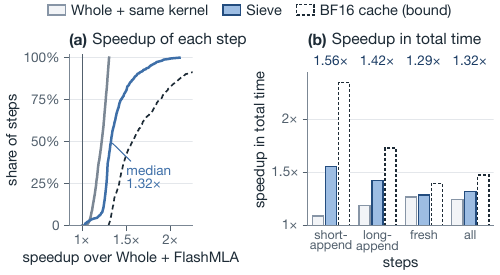}
  \caption{\sys is faster than Whole + FlashMLA on almost every step of the trace, and most on steps of appends. (a) Speedup of each prefill step. (b) Speedup in the total time of each step type; the numbers above are \sys's.}
  \label{fig:mix}
\end{figure}

We evaluate \sys at the level of one attention call, and ask how its speedup varies across request shapes (\S\ref{sec:eval-coverage}), how much faster it is on the prefill steps of an agentic trace (\S\ref{sec:eval-mix}), where that speedup comes from (\S\ref{sec:eval-ablation}), and what the planning and the buffer cost (\S\ref{sec:eval-overhead}).

\subsection{Setup}

\paragraph{Testbed.}
We use one node with 8 datacenter GPUs and replay every call as a CUDA graph, reporting the median of 30 rounds.
We run the attention layers of Hy4 (64 query heads per GPU, $k = 2048$) under eight-way context parallelism, with the \topk selections that the model computes.

\paragraph{Workloads.}
The \emph{request space} consists of batches of 8 requests of one shape $q$@$L$, built from sessions of the trace; $q$ ranges from 256 to 16K and $L$ from 16K to 400K, plus fresh prefills of 4K--64K tokens.
The \emph{trace steps} are all prefill steps of the replay window, each rebuilt from its own requests.
We name a step by the requests it contains: a \emph{fresh step} contains a fresh prefill, a \emph{long-append step} contains a long append but no fresh prefill, and a \emph{short-append step} contains only short appends.

\paragraph{Metric.}
We time one attention call, from its first kernel to the end of the attention, including all conversion, and report its speedup over Whole + FlashMLA on the same selections.
Over trace steps, we report the speedup in total time, which weights each step by its duration.

\paragraph{Baselines.}
Every baseline except per-query conversion produces outputs bitwise identical to \sys, on every call of both workloads and on tests that cover both modes and their mix within a batch, ring reuse with fewer slots than requests, padded \topk rows, and empty requests.
\begin{itemize}
\item \textbf{Whole + FlashMLA}: whole-context conversion with the gather-and-convert kernel of vLLM, then FlashMLA's BF16 sparse prefill kernel. This is vLLM's FP8 path for DSA prefill, and SGLang's \texttt{flashmla\_\allowbreak{}sparse} backend works the same way.
\item \textbf{Per-query conversion}: FlashMLA's sparse FP8 kernel, which converts each selected entry inside the attention, once for every query that selects it.
\item \textbf{Whole + same kernel}: whole-context conversion followed by our persistent BF16 kernel, which separates the gain of our kernel from that of converting less.
\item \textbf{Separate deduplication}: the union of each request converted by separate planning and conversion kernels, as in an SGLang draft~\cite{sglang-36446}, followed by our BF16 kernel.
\item \textbf{BF16-cache bound}: our BF16 kernel on a cache stored in BF16, which needs no conversion at all and bounds what any conversion scheme can reach with this kernel.
\end{itemize}

\subsection{Request Space}
\label{sec:eval-coverage}

\sys is fastest on short appends to long contexts, where agentic requests lie (Figure~\ref{fig:coverage}).
It is faster than Whole + FlashMLA by a median of $1.31\times$, by $3.2\times$ on appends of 256 tokens to 208K-token contexts, where most requests of the trace lie, and by $5.1\times$ on 400K-token contexts.
The speedup grows with the context and shrinks with the number of new tokens, because both leave a larger share of the context converted but unread.
Fresh prefills and appends to short contexts leave little to save.
\sys routes most of them to whole-context conversion with the same kernel, where fresh prefills run $1.28\times$ faster than Whole + FlashMLA.

\subsection{Trace Steps}
\label{sec:eval-mix}

\sys is faster than Whole + FlashMLA on all but one of the prefill steps of the trace, which mix request types, and slower on none (Figure~\ref{fig:mix}).
On the 56\% of steps that contain only appends, it is $1.43\times$ faster, and over all steps it is $1.32\times$ faster.
By step type, \sys is $1.56\times$ faster on short-append steps, $1.42\times$ on long-append steps, and $1.29\times$ on fresh steps.
This is because conversion takes the largest share of a step's time on short-append steps (\S\ref{sec:mot-cost}).
Against the BF16-cache bound, which needs no conversion at all, \sys comes close on fresh steps; the gap that remains is on short appends, whose attention is too short to hide the conversion.

Over the trace, \sys is also $1.96\times$ faster than per-query conversion, which converts the entries that many queries share again for each of them.

\subsection{Where the Speedup Comes From}
\label{sec:eval-ablation}

\begin{figure*}[t]
  \centering
  \figtwo{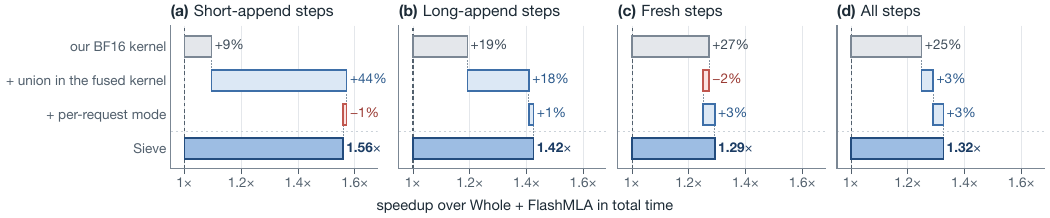}
  \caption{Where \sys's speedup comes from: each part speeds up the trace steps that the others cannot. Speedup over Whole + FlashMLA in total time, adding one part at a time until the bar is \sys; labels give each part's gain over the previous bar.}
  \label{fig:ablation}
\end{figure*}

Each part of \sys speeds up the steps that the others cannot (Figure~\ref{fig:ablation}).
Our BF16 kernel, with the same whole-context conversion, makes fresh steps $1.27\times$ faster and all steps $1.25\times$ faster.
Converting every request's union in the fused kernel adds 44\% on short-append steps and 18\% on long-append steps, where whole-context conversion converts many entries that no query reads.
Choosing the mode per request adds 3\% on fresh steps, where it converts the fresh prefills in \extent mode and the appends that share their step in \union mode.

Deduplication and fusion help only together: deduplicating in a separate pass, or fusing without deduplicating, is each slower than whole-context conversion with the same kernel over the trace, whereas together, with the mode chosen per request, they make long-append steps 20\% faster and short-append steps 42\% faster.
\sys is $1.09\times$ faster than separate deduplication over the trace, mostly because it does not slow fresh steps.

Choosing per request also beats any choice per step: even the faster of the two modes for each step, chosen after the fact, takes 1.5\% more time than the per-request rule, because the requests of a step need different modes.
Without \union mode, short-append steps would take $2.6\times$ as long.

\subsection{Overheads, Robustness, and Memory}
\label{sec:eval-overhead}

\begin{figure}[t]
  \centering
  \figone{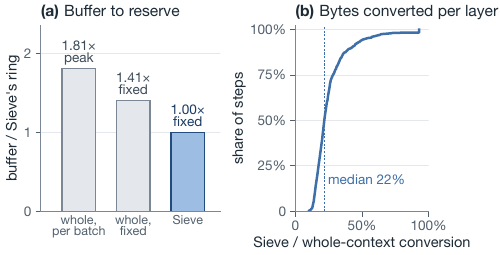}
  \caption{\sys converts a median of 22\% of the bytes within a fixed buffer, over the prefill steps of the trace. (a) Conversion buffer per GPU, relative to \sys's ring: the peak over the steps for a workspace sized to the batch, and the reserved size otherwise. (b) Bytes that \sys converts and writes per layer, relative to whole-context conversion.}
  \label{fig:memory}
\end{figure}

\paragraph{Planning.}
The planner takes 0.04--0.17\,ms per call, against 0.5--3.1\,ms for a sort-based implementation of the same layout with \texttt{torch.unique}; the union estimate takes about 5\,$\mu$s.
Where there is little to convert, batch dispatch avoids the planner and the fused path altogether, routing 17\% of the steps to whole-context conversion with the same kernel.
Without it, 4\% of the steps would be more than 10\% slower than that path; with it, none is.

\paragraph{Robustness.}
The policy does not depend on precise constants: changing the exponent $\beta$ of the union estimate by 0.1 in either direction changes the total time by less than 0.1\%, and any dispatch threshold $\kappa_0$ between 150K and 400K positions changes it by at most 0.2\%.

\paragraph{Memory and traffic.}
\sys converts and writes a median of 22\% of the bytes that whole-context conversion does (Figure~\ref{fig:memory}b), which is where the savings of late materialization come from.
Its ring has a fixed size, whereas whole-context conversion either sizes its workspace to the batch, which peaks at 1.8 times the ring over the steps of the trace, or reserves 1.4 times it up front and splits larger batches into several passes (Figure~\ref{fig:memory}a).
A buffer that holds only each request's union, as separate deduplication uses, would also grow with the batch.
When a batch has more requests than slots, later requests reuse the slots of earlier ones; a slot for every request would save only 0.1\% of the total time.

\section{Related Work}

\paragraph{Selective conversion.}
An SGLang draft for DSA prefill~\cite{sglang-36446} deduplicates the selections with a pipeline of separate kernels and a compact buffer that grows with the union.
FlashInfer and vLLM similarly convert each selected 4-bit KV entry once per request into a separate workspace, choosing union or dense mode on the host~\cite{flashinfer-9527,vllm-69738}.
Another SGLang patch~\cite{sglang-36087} converts only the pages that a dense MLA batch references; for sparse attention, whose selections touch most pages, little of this saving remains.
SGLang's \texttt{flashmla\_\allowbreak{}auto} backend chooses per batch, on the host, between whole-context and per-query conversion~\cite{sglang-dsa}.
In contrast, \sys chooses per request, on the GPU, between converting the union and converting the whole context, hides the conversion under the attention in one kernel, and bounds its memory with a ring.

\paragraph{Cross-query reuse.}
Because neighboring queries select overlapping entries, several recent kernels process a handful of adjacent queries as a group and compute the attention over the group's union.
LiteDSA~\cite{litetopk} runs the attention over those deduplicated selections and masks each query back to its own, QUILT~\cite{quilt} loads and dequantizes what the group shares once and drops the lowest-ranked of the entries left over, and PageWeaver~\cite{pageweaver} builds groups from queries whose selected pages overlap.
\sys shares the conversion instead of the attention: its unit is a whole request rather than a few adjacent queries, and the attention reads each query's own entries unchanged.
It also picks deduplication per request, converting the whole context for fresh prefills.

\paragraph{Low-precision KV and attention kernels.}
Storing KV in low precision and computing in BF16 or FP16 is common practice~\cite{flashinfer,qserve,kivi}, as is the analogous split for weights~\cite{marlin}.
FlashMLA's FP8 sparse decode kernel converts each selected entry in shared memory~\cite{flashmla-fp8}, and FlashInfer's MLA path converts per query on each tile it loads~\cite{flashinfer-fp8mla}.
SGLang's Q8KV8 path~\cite{sglang-q8kv8} instead computes in FP8, which removes the conversion but changes the model's numerics.
\sys converts each selected entry at most once per request and keeps the BF16 numerics bit for bit.

\paragraph{Sparse attention.}
DSA~\cite{dsv32} selects entries per query with a learned indexer, while native sparse attention~\cite{nsa} combines compressed attention, block selection, and a sliding window.
Several systems reduce the cost of this selection or of the attention it feeds: LiteTopK~\cite{litetopk} filters candidates while the indexer scores them, so that the full score matrix is never materialized, IndexCache~\cite{indexcache} reuses indices across layers, PIVOT~\cite{pivot} indexes groups of queries together, and TensorRT-LLM reuses selections across decode steps~\cite{trtllm-gvr}; HiSparse~\cite{hisparse} and ECHO~\cite{echo} offload sparse-attention KV.

\paragraph{Late materialization.}
Column stores choose when to build tuples from columns: early, before the operators that filter the data, or late, after them.
Abadi et al.~\cite{abadi-materialization} show that late materialization saves the work spent on tuples that selective predicates drop, but that neither strategy is best for every query and that a planner must therefore choose.
\sys makes the same choice per request, with the indexer as the filter and the attention as the consumer, and estimates the union with linear counting~\cite{linearcounting}.

\paragraph{Persistent kernels and cross-block synchronization.}
Our BF16 kernel follows the warp-specialized designs of FlashAttention-3~\cite{fa3} and FlashMLA~\cite{flashmla}, but runs persistently and claims queries dynamically.
Other systems also restructure how kernels share a device: POD-Attention~\cite{pod} binds prefill and decode work to SMs at run time, NanoFlow~\cite{nanoflow} overlaps operations with complementary resource use inside a device, and MPK~\cite{mpk} fuses whole stages into one kernel.
cuSync~\cite{cusync} synchronizes dependent kernels at tile granularity and notes that consumers scheduled before their producers can occupy SMs and deadlock.
DeepEP~\cite{deepep} limits the SMs that its communication kernels use, so that computation keeps the rest.
\sys applies dynamic claiming to an in-operator producer--consumer pair whose producer work appears only after indexing, under partial residency.

\paragraph{Serving long contexts.}
Context-parallel prefill~\cite{metacp}, prefill--decode disaggregation~\cite{distserve,mooncake}, and paged KV management~\cite{vllm} determine the batches that \sys sees; \sys is orthogonal to them and plugs in at the attention layer.

\section{Conclusion}

Serving systems with FP8 KV caches convert either the whole context before sparse attention or every selected entry once per query, yet the queries of an agentic append read a small, overlapping, and scattered part of a long context.
\sys chooses late materialization per request and hides it under the attention, with output bitwise identical to whole-context conversion.
On the prefill steps of an agentic trace, \sys is $1.43\times$ faster than whole-context conversion followed by FlashMLA on the 56\% of steps that contain only appends, and $1.32\times$ faster on average.
Lower-precision caches make each conversion more expensive, so converting each entry only once will matter more.

\bibliographystyle{ACM-Reference-Format}
\bibliography{refs}

\end{document}